\documentclass[aps,prl,reprint,superscriptaddress,amsmath,amssymb,floatfix,nobibnotes]{revtex4-2}
\usepackage[T1]{fontenc}
\usepackage[utf8]{inputenc}
\usepackage{lmodern,microtype,graphicx,bm}
\usepackage[hidelinks]{hyperref}
\begin{document}
\title{Self-Oscillating Magnetic Bragg Mirror}
\author{Shuai Zhang}
\affiliation{National Laboratory of Solid State Microstructures and School of Physics, Nanjing University, Nanjing 210093, China}

\author{Mingwei Wu}
\affiliation{National Laboratory of Solid State Microstructures and School of Physics, Nanjing University, Nanjing 210093, China}

\author{Jiarui Niu}
\affiliation{National Laboratory of Solid State Microstructures and School of Physics, Nanjing University, Nanjing 210093, China}

\author{Zeyi Zhu}
\affiliation{National Laboratory of Solid State Microstructures and School of Physics, Nanjing University, Nanjing 210093, China}

\author{Haoxiang Xu}
\affiliation{National Laboratory of Solid State Microstructures and School of Physics, Nanjing University, Nanjing 210093, China}

\author{Mengdi Yin}
\affiliation{National Laboratory of Solid State Microstructures and School of Physics, Nanjing University, Nanjing 210093, China}
\affiliation{State Key Laboratory of Spintronics, Nanjing University, Suzhou 215163, China}

\author{Ronghua Liu}
\email[Contact author: ]{rhliu@nju.edu.cn}
\affiliation{National Laboratory of Solid State Microstructures and School of Physics, Nanjing University, Nanjing 210093, China}
\affiliation{State Key Laboratory of Spintronics, Nanjing University, Suzhou 215163, China}

\begin{abstract}
We predict a self-oscillating magnetic Bragg mirror formed by a pinned chiral soliton lattice. Micromagnetic simulations with CrNb$_3$S$_6$ parameters show that monochromatic spin-wave pumping deforms the lattice front and destabilizes a collective phason mode. On the same pump-periodic background, replacing the full micromagnetic sideband response by its instantaneous limit stabilizes the front mode at the tested drives, establishing the essential role of retarded magnon backaction. Coupled-mode theory relates the delayed feedback to magnon population relaxation and broad, overlapping front resonances. An exact dissipative energy balance identifies net Stokes scattering as the power source sustaining the oscillation. Front and radiating phason branches exhibit distinct frequency dependences on lattice length. The reflected frequency comb provides a spectral readout of this motion, with spacing tunable by drive amplitude at fixed pump frequency.
\end{abstract}
\maketitle
\raggedbottom

\textit{Introduction}---Bragg mirrors couple counterpropagating waves through periodic order, producing stop bands \cite{photonic,robertson}. Their reflection band and phase respond to strain and displacement \cite{fibergrating}, coupling optical fields to elastic motion \cite{optocrystal}. In cavity optomechanics, the finite photon lifetime delays radiation pressure, creating feedback that can overcome mechanical damping and drive self-oscillation \cite{r1,arcizet,r2,carmon}. Frequency-dependent reflectivity can also produce Doppler amplification without an external cavity \cite{karrai}. Stokes and anti-Stokes scattering supply and remove vibrational energy, respectively \cite{brillouin,kang}. The common element is feedback between wave scattering and the motion of the reflector.

Magnetic periodicity similarly controls spin-wave propagation \cite{magnonreview,grooves}. In a chiral soliton lattice (CSL), the same magnetic order provides both a Bragg grating of $2\pi$ kinks \cite{r8,r9} and collective displacement modes, or phasons \cite{r10}. X-ray and neutron diffraction probe its spatial order \cite{honda,sans,bykov}, while phason motion modulates the local Bragg phase. Related studies have examined coupling of CSL phasons to cavity photons \cite{r11}, magnon-induced memory forces on domain walls \cite{kim2018}, and sidebands from vortex and spiral dynamics \cite{heins2026,liu2026}. For a pinned CSL to realize this feedback principle, the scattered magnons must supply enough gain to destabilize an internal phason and sustain its motion against damping.

\begin{figure}[!b]
\centering
\includegraphics[width=\columnwidth]{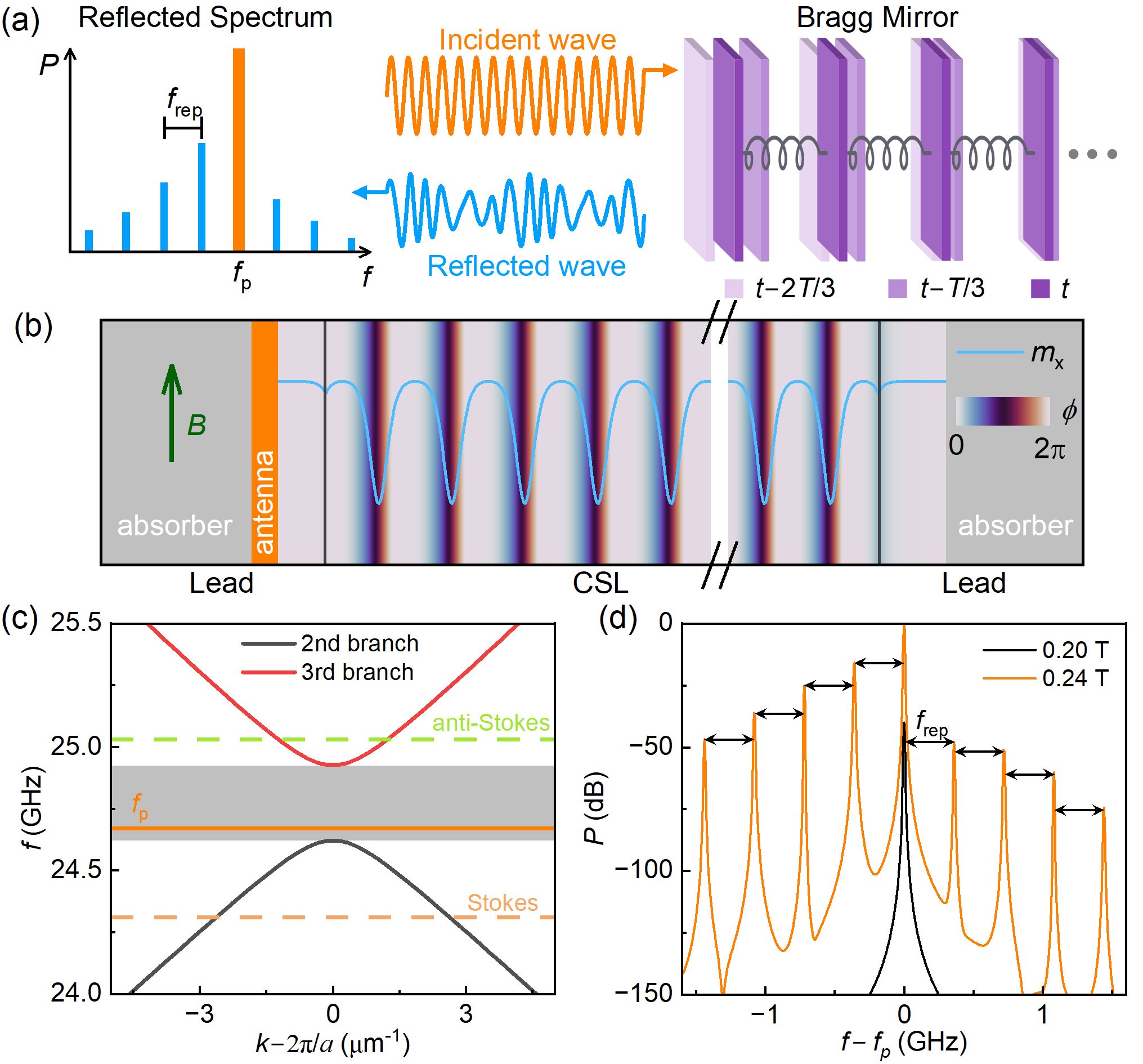}
\caption{Self-oscillating magnetic Bragg mirror. (a) Schematic of a monochromatic incident wave (orange), the reflected wave (blue), and its comb spectrum with spacing $f_{\rm rep}=1/T$. The planes mark kink positions at $t$, $t-T/3$, and $t-2T/3$, with the darkest shade indicating $t$. Their spread is largest at the illuminated front. Springs represent elastic coupling. Kink motion produces sidebands that feed back on the front. (b) Antenna, pinned 29-kink CSL (seven kinks shown), and absorbing leads. Color and the blue line show the in-plane angle $\phi$ and $m_x$ of the relaxed three-dimensional state, respectively. (c) Second and third magnon branches fitted to a 100-kink ring near $k=2\pi/a$. Gray marks the second-order Bragg gap. Horizontal lines mark the pump and first Stokes and anti-Stokes frequencies. (d) Left-lead $m_z$ spectra at $b=0.24$ T (orange, inside the comb window) and $0.20$ T (black, below onset), normalized to their respective local carriers. The black trace is offset by $-40$ dB. Arrows mark $f_{\rm rep}$. The spectra use a 160 ns Hann window and $\alpha=0.0025$.}
\label{fig:1}
\end{figure}

In this Letter, we predict that a monochromatic spin-wave flux turns a pinned CSL into a self-oscillating magnetic Bragg mirror [Fig.~\ref{fig:1}(a)]. Magnon radiation pressure deforms the lattice front, and kink motion generates sidebands whose delayed feedback destabilizes a collective phason through a secondary Hopf bifurcation. At the tested drives, replacing the full micromagnetic sideband response by its instantaneous limit stabilizes the front mode on the same pump-periodic orbit. Coupled-mode theory traces this response to magnon population relaxation and broad, overlapping front resonances. An exact dissipative energy balance identifies net Stokes scattering as the power source sustaining the oscillation. The reflected frequency comb provides a spectral readout of this motion, with spacing tunable by drive amplitude at fixed pump frequency.

\textit{Magnetic Bragg mirror and phason frequency comb}---We model a $40\times40$ nm$^2$ CrNb$_3$S$_6$ wire along the monoaxial Dzyaloshinskii--Moriya axis $c\parallel z$ \cite{r26}. A transverse field $B=0.204$ T stabilizes 29 kinks in a 1.94 $\mu$m segment between ferromagnetic leads ($D=0$) and absorbing ends [Fig.~\ref{fig:1}(b)]. An antenna in the left lead applies $b\sin(2\pi f_{\mathrm p}t)$ along $c$. The interior kink spacing $a=66.2$ nm opens a second-order Bragg gap at $k=2\pi/a$, from 24.62 to 24.93 GHz [Fig.~\ref{fig:1}(c)]. The pump at $f_{\mathrm p}=24.67$ GHz lies near the gap's lower edge, and both edges lie within the propagating lead band.

\begin{figure}[t!]
\centering
\includegraphics[width=\columnwidth]{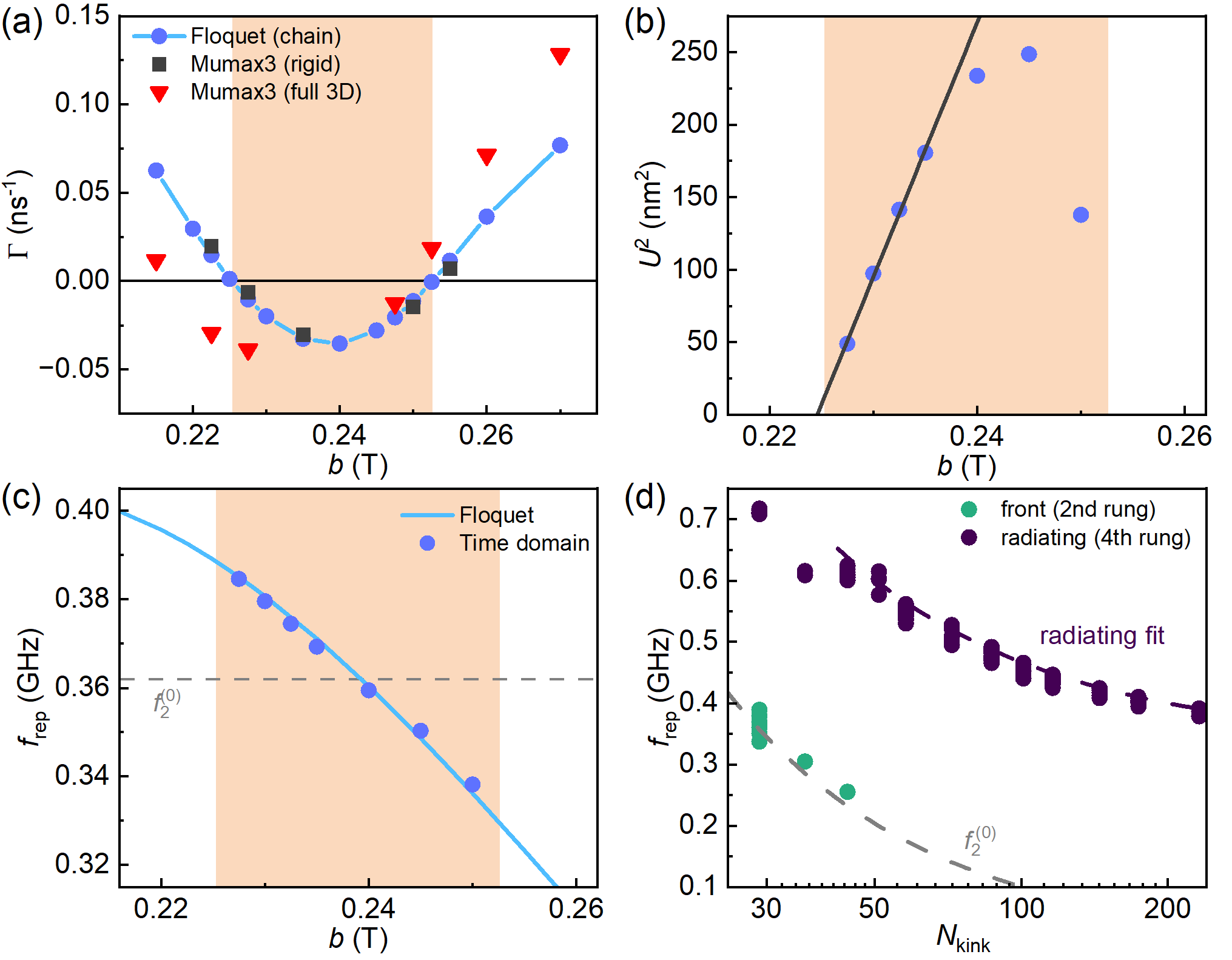}
\caption{Hopf instability and mode selection. (a) Net damping rate $\Gamma$ of the front mode versus drive amplitude $b$, obtained from chain Floquet analysis (circles) and exponential fits to MuMax3 transients for the 40-nm wire with a rigid cross section (squares) or full 3D resolution (triangles). Negative $\Gamma$ indicates growth. (b) Squared amplitude $U^2=\sum_j\langle\delta u_j^2\rangle$ of the slow kink motion, with a linear fit near onset. (c) Comb spacing from time-domain simulations (points) and the front-mode frequency from Floquet analysis (solid line), both obtained from the reference chain. The horizontal dashed line marks the undriven, undamped second rung $f_2^{(0)}$. Shading in (a)--(c) indicates the Floquet instability window of the chain. (d) Comb spacing versus kink count for the front and radiating families, with multiple pump amplitudes per length. The dashed curves show the bare second rung and a fit to the radiating family (End Matter B). The wire cross section is $40\times40$ nm$^2$ and $\alpha=0.0025$.}
\label{fig:2}
\end{figure}

The reference chain uses 1.5-nm longitudinal cells with a rigid cross section, MuMax3 interaction stencils \cite{r29}, and the full magnetostatic interaction of a column of prisms \cite{r30}  (End Matter A). At Gilbert damping $\alpha=0.0025$, the pump-periodic orbit is unstable between $b_{H1}=0.2253$ T and $b_{H2}=0.2526$ T [Fig.~\ref{fig:2}(a)]. A complex Floquet pair $\lambda=-\Gamma\pm i\Omega$ crosses to $\Gamma<0$, identifying a secondary Hopf (Neimark--Sacker) bifurcation. The mode continues from the second undriven phason rung and concentrates on the first six kinks. The squared slow displacement amplitude grows linearly above the lower edge [Fig.~\ref{fig:2}(b)], and no hysteresis is resolved at either edge, supporting a supercritical onset. With a resolved cross section, MuMax3 transients bracket both instability edges, and a separate ramped run recovers the comb (End Matter B). The peaks are strongest in reflection [Fig.~\ref{fig:1}(d)], with the first reflected Stokes line 16--17 dB below the incident tone. For the sampled comb states of the reference front branch,
\begin{equation}
\begin{gathered}
f_n=f_{\mathrm p}+nf_{\rm rep},\qquad n\in\mathbb Z,\\
f_{\rm rep}\simeq |\operatorname{Im}\lambda_{\rm front}(b)|/(2\pi).
\end{gathered}
\label{eq:comb}
\end{equation}

The continued Floquet frequency falls from 0.39 to 0.33 GHz across the instability window, crossing the undriven second-rung frequency. The comb spacing from the finite-amplitude chain dynamics agrees with the linear Floquet frequency to within 0.6\% at the sampled drives [Fig.~\ref{fig:2}(c)]. Thus the reflected spectrum resolves the internal motion of the unstable front at fixed pump frequency.

The dependence of the comb spacing on lattice length further reveals two distinct phason branches [Fig.~\ref{fig:2}(d)]. The front branch in short lattices originates from the second bare phason rung, while a branch connected to the fourth rung radiates a phason wave into the interior of longer lattices [27]. At $b=0.29$ T, the radiating-branch spacing decreases from 0.49 GHz at 72 kinks to 0.39 GHz at 232 kinks, much more slowly than the bare phason frequencies.

\begin{figure}[tbp]
\centering
\includegraphics[width=\columnwidth]{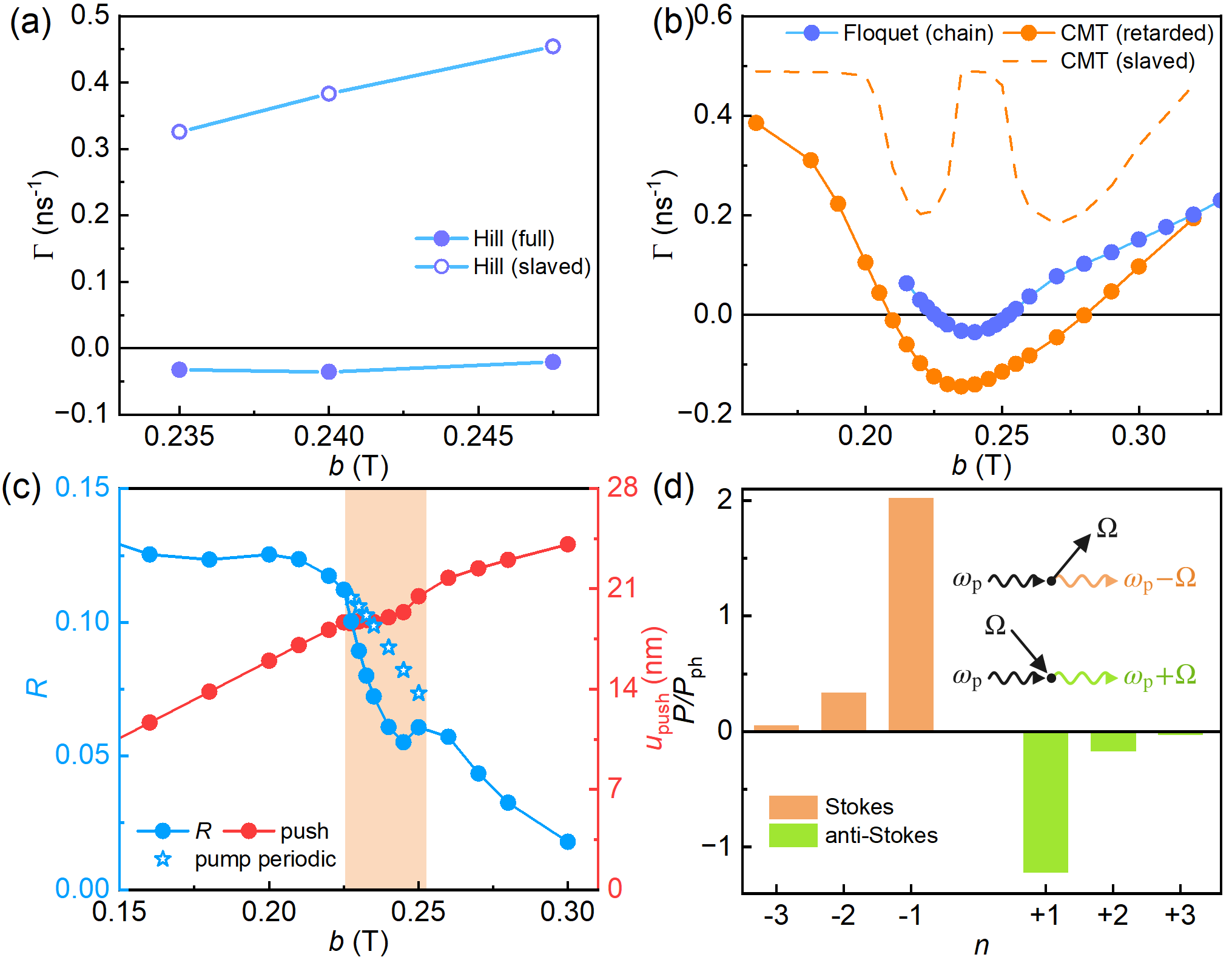}
\caption{Retarded magnon backaction and phason power balance. (a) Front-mode damping from the micromagnetic Floquet--Hill calculation at $b=0.235$, 0.240, and 0.2475 T. Filled symbols use the full response $\Sigma_H(\lambda)$ and open symbols the instantaneous (slaved) response $\Sigma_H(0)$ on the same pump-periodic orbit. Lines guide the eye. (b) Chain Floquet damping (blue) and CMT damping with full (orange solid) or instantaneous (orange dashed) response. (c) Carrier reflectance $R$ and maximum time-averaged kink displacement $u_{\rm push}$ of the driven chain. Open stars give the carrier reflectance of the continued pump-periodic orbit at the same drive. Filled blue circles within the shaded window show the saturated comb. (d) Signed sideband contributions to the phason power in Eq.~(\ref{eq:MR}) at $b=0.235$ T, normalized to the slow-mode dissipation $P_{\rm ph}$. The displayed orders sum to 0.99. The inset depicts Stokes emission and anti-Stokes absorption of a phason. All panels use the reference wire and $\alpha=0.0025$.}
\label{fig:3}
\end{figure}

\textit{Retarded magnon backaction}---In the Floquet--Hill eigenproblem for the chain, eliminating nonzero pump harmonics gives the response kernel $\Sigma_H(\lambda)$ acting on the zero harmonic \cite{r36,r28}. For the instantaneous-response control we replace it by $\Sigma_H(0)$ while retaining the same pump-periodic orbit, direct block, and full magnetostatic interaction (End Matter C). The matched front mode grows with the full response and decays with the instantaneous response at each sampled drive [Fig.~\ref{fig:3}(a)]. At $b=0.240$ T, the damping changes from $-0.0353$ to $+0.383$ ns$^{-1}$. Halving the longitudinal cell size to 0.75 nm and retuning the pump to 24.610 GHz to match the fractional gap detuning gives $-0.0487$ and $+0.446$ ns$^{-1}$, respectively. The sign reversal shows that the frequency dependence of the sideband response is required for this front mode to grow at the sampled drives.

To elucidate the physical origin of this retarded backaction, we develop a coupled-mode theory (CMT) of magnon scattering from the deformable lattice. Near the gap, two magnon envelopes $\psi_\pm$ propagate at velocities $\pm v$ about $k=\pm G$, where $G=2\pi/a$. In the pump frame they couple through the phase of the displaced grating. Their equations and the elastic kink dynamics are
\begin{equation}
\begin{aligned}
i(\partial_t\pm v\partial_z)\psi_\pm={}&(\Delta-i\eta)\psi_\pm+\kappa e^{\mp2iGu}\psi_\mp\\
&+(\sigma_s|\psi_\pm|^2+\sigma_x|\psi_\mp|^2)\psi_\pm,\\
M(\ddot u_j+2\Gamma_0\dot u_j)={}&k_s(u_{j+1}-2u_j+u_{j-1})\\
&+\int w_j(z)f(z)\,dz.
\end{aligned}
\label{eq:CMT}
\end{equation}
Here $\Delta$ is the angular detuning of the gap center from the pump, $\eta$ is the magnon amplitude decay rate, $\kappa$ is the angular-frequency half-gap, and $\sigma_s,\sigma_x$ are self- and cross-Kerr coefficients. Each kink has displacement $u_j$, mass $M$ per cross-sectional area, intrinsic amplitude damping $\Gamma_0\simeq197\alpha$ ns$^{-1}$, and spring coupling $k_s$ to its neighbors. The weights $w_j$ interpolate the kink coordinates into $u(z,t)$ and project the magnon force onto the kinks.

Momentum transfer from the Bragg-coupled waves gives the force density
\begin{equation}
f=-\frac{4G\kappa}{\omega_{\mathrm p}}\operatorname{Im}\!\left(e^{-2iGu}\psi_+^*\psi_-\right).
\label{eq:force}
\end{equation}
Here $\omega_{\mathrm p}=2\pi f_{\mathrm p}$ and $|\psi_\pm|^2$ is an energy density. We calibrate the CMT coefficients independently from equilibrium phasons, Bloch waves, and lead calculations \cite{r28} (End Matter C). The steady push stretches the front, shifting the local angular Bragg frequency by $-vG\,\partial_z u_0$ to leading order in the steady strain $\partial_z u_0$. The resulting downshift lets magnons penetrate the initially reflecting region. Kerr shifts also contribute to that detuning. With the Kerr terms removed, the reference CMT front mode remains damped across $0.24\le b\le0.30$ T. In the chain, carrier reflectance falls as the push increases [Fig.~\ref{fig:3}(c)]. At the same drive, the saturated comb further reduces carrier reflection relative to the continued pump-periodic orbit (End Matter D).

Beyond the steady deformation, the dynamical coupling between magnons and kinks provides feedback on the phason motion. A small phason displacement scatters the pump into sidebands, which propagate through the driven front and act back on the kinks. Linearizing CMT about its pumped steady state and eliminating the magnon fluctuations gives
\begin{equation}
\begin{gathered}
\left[M(\lambda^2+2\Gamma_0\lambda)\mathbf I+\mathbf K_{\rm eff}\right]\mathbf u
=\boldsymbol{\Sigma}_F(\lambda)\mathbf u,\\
\boldsymbol{\Sigma}_F(\lambda)=\mathbf F(\lambda\mathbf I-\mathbf L)^{-1}\mathbf V.
\end{gathered}
\label{eq:response}
\end{equation}
Here $\mathbf u$ is the kink fluctuation vector and $\mathbf K_{\rm eff}$ includes both elastic stiffness and the direct force derivative. In the linearized magnon equation $\dot{\mathbf m}=\mathbf L\mathbf m+\mathbf V\mathbf u$, $\mathbf m$ contains the envelope fluctuations and their conjugates. The force from these fluctuations is $\mathbf F\mathbf m$. Kink motion generates sidebands through $\mathbf V$. Their propagation and relaxation under $\mathbf L$ determine the force fed back through $\mathbf F$. For a weakly perturbed, isolated mode with a force response smooth on the damping scale, projection gives
\begin{equation}
\begin{gathered}
\Gamma_m\equiv\Gamma_0-\Gamma\simeq\frac{\operatorname{Im}\Sigma_F(i\Omega)}{2M\Omega},\\
\Omega^2\simeq\Omega_0^2-\frac{\operatorname{Re}\Sigma_F(i\Omega)}{M},
\end{gathered}
\label{eq:gain}
\end{equation}
where $\Sigma_F$ is the projected response and $\Omega_0$ is the reference frequency with that response omitted (End Matter C). The force component in phase with displacement shifts the frequency, and the component in phase with velocity changes the damping. The threshold occurs at $\Gamma_m=\Gamma_0$.

The full CMT yields $\Gamma_m>\Gamma_0$ over a finite drive interval, although it overestimates the gain relative to the micromagnetic calculation. By contrast, freezing the force response at zero frequency keeps the front mode damped [Fig. 3(b)]. For this mode, the instantaneous force is nonreciprocal and can do work, but its gain is insufficient to overcome intrinsic damping. Sideband probes dwell in the deformed front for about 0.5 ns, comparable to $1/\Omega$. At $b=0.24$ T a nonoscillating relaxation pole accounts for 56\% of the projected retarded gain, while each overlapping oscillatory pole accounts for at most 11\% \cite{r28}. The retarded gain varies gently over the sampled phason frequencies. Resonant magnon mixing shares the same three-wave vertex \cite{r13,r34,liu2026}; here the delayed force arises from the open scattering response distributed across the deformed grating. For the fixed CMT front-mode profile, the force phase relative to displacement accounts for most of the work imbalance between the sidebands. The Stokes force has a larger quadrature fraction, which outweighs the modest difference in force magnitudes \cite{r28}. The resulting net sideband work supplies gain to the front mode.

\textit{Energy source and operating range}---The linear force response accounts for the onset of motion. To determine what sustains it at finite amplitude, we use the magnetization spectrum of the saturated micromagnetic comb. Let $\mathbf c_{i,mn}$ be the complex Fourier coefficient of the magnetization direction in cell $i$ at angular frequency $\omega_{mn}=2\pi(mf_{\mathrm p}+nf_{\rm rep})$. The Gilbert power dissipated in one physical line is \cite{r28}
\begin{equation}
D_{mn}=\frac{2M_s}{\gamma}\sum_i\alpha_i\Delta V\,
\omega_{mn}^2|\mathbf c_{i,mn}|^2.
\label{eq:line-loss}
\end{equation}
Here $M_s$ is the saturation magnetization, $\gamma$ is the magnitude of the gyromagnetic ratio, $\alpha_i$ is the local Gilbert damping, and $\Delta V$ is the cell volume. The factor of two accounts for both Fourier partners of a single physical line. The cell sum includes the lattice, leads, and absorbers.

On the smooth incommensurate two-frequency branch emerging from onset, projection of the Landau--Lifshitz--Gilbert equation onto the slow phase gives the exact dissipative Manley--Rowe balance \cite{r31,r28} (End Matter D),
\begin{equation}
P_{\rm ph}=f_{\rm rep}\sum_{m\geq1,\,n}(-n)
\frac{D_{mn}}{mf_{\mathrm p}+nf_{\rm rep}}.
\label{eq:MR}
\end{equation}
Here $P_{\rm ph}$ sums the Gilbert loss in the slow $m=0$ lines. In the sum, each pair is represented by its member with $m\geq1$, and its frequency retains its sign. The weight $-nf_{\rm rep}/(mf_{\mathrm p}+nf_{\rm rep})$ converts the nonnegative loss $D_{mn}$ into a signed contribution to the phason power. At the positive frequencies shown in Fig.~\ref{fig:3}(d), Stokes orders supply power and anti-Stokes orders remove it. The carrier has zero weight. At $b=0.235$ T the Stokes contribution exceeds the anti-Stokes loss. The displayed orders with $|n|\leq3$ sum to $0.99P_{\rm ph}$, and the balance using the full spectrum closes to within 0.2\%. The net Stokes transfer thus supplies the power dissipated by the phason. Within CMT, finite displacement weakens first-sideband coupling until the cycle-averaged work balances friction.

\begin{figure}[tbp]
\centering
\includegraphics[width=\columnwidth]{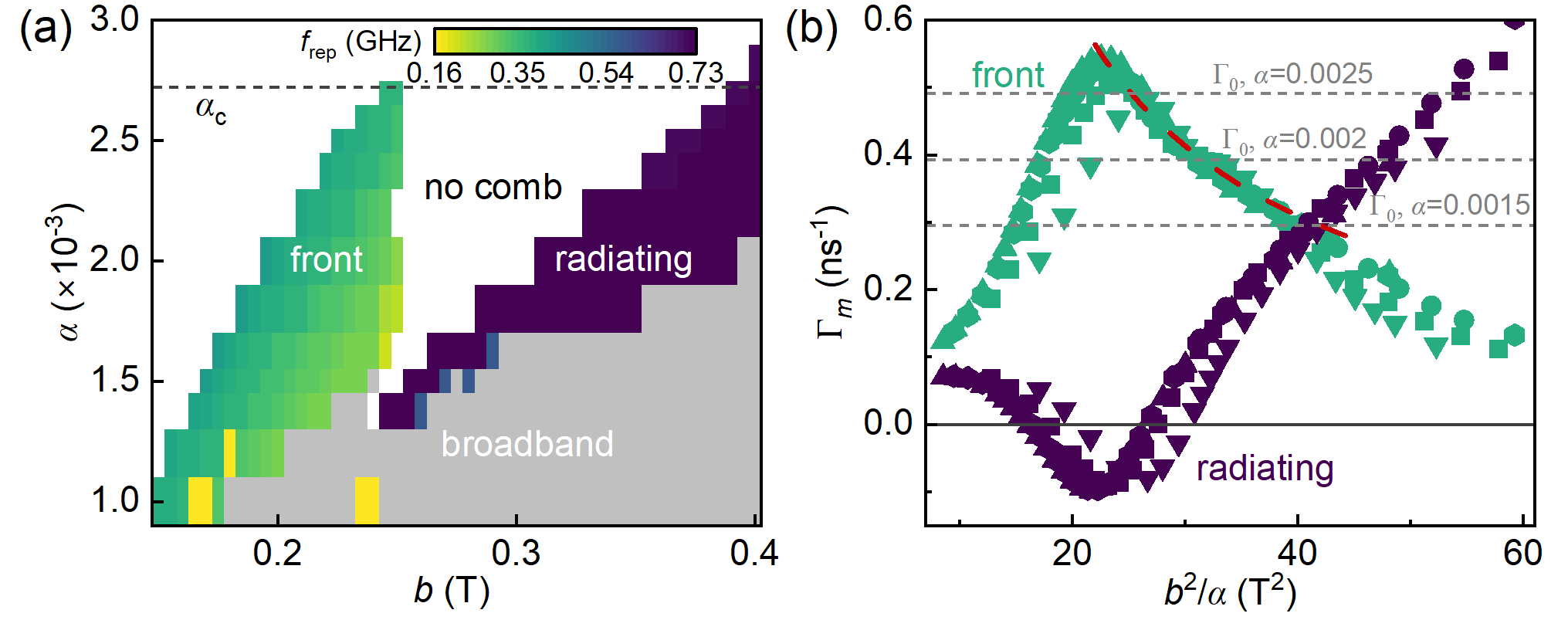}
\caption{Driven response and phason gain. (a) Finite-time spectral classification from 714 chain simulations of the 40-nm wire (End Matter E). Color gives the spacing of a clean comb (first Stokes line $\geq 60$~dB above the spectral median). Gray denotes broadband or transient responses; white denotes the no-comb class. The short-dashed line marks the front-mode damping limit $\alpha_c\approx0.0027$ ($\eta/\kappa=0.71$). (b) Floquet magnon gain $\Gamma_m=\Gamma_0-\Gamma$ for the front and radiating modes versus $b^2/\alpha$. Symbols denote $\alpha=0.0015$ (down triangles), 0.002 (squares), 0.0025 (circles), 0.0027 (hexagons), and 0.003 (up triangles). The red dashed guide follows $A_g\alpha/b^2$ on the descending side of the front branch. Gray dashes give $\Gamma_0$ at the three lowest $\alpha$ values.}
\label{fig:4}
\end{figure}

The competition between phason gain and intrinsic damping also determines the operating range of self-oscillation. For the reference pump and geometry, the intrinsic damping $\Gamma_0$ grows linearly with $\alpha$, while the peak front-mode gain changes only weakly. The front-mode window closes near $\alpha_c=0.0027$ [Fig.~\ref{fig:4}(a)], where $\max_b\Gamma_m^{\rm front}(b,\alpha_c)=\Gamma_0(\alpha_c)$. Within each mode family, plotting gain against $b^2/\alpha$ approximately aligns the curves, especially on the high-drive side [Fig.~\ref{fig:4}(b)]. The scaling is consistent with a stored magnon population set by absorbed power divided by the magnon decay rate. On the descending side of the front-mode gain maximum, the gain approximately follows $A_g\alpha/b^2$, with $A_g=12.4$ T$^2$ ns$^{-1}$. Both this gain and $\Gamma_0$ scale linearly with $\alpha$. Their crossing gives $b_{H2}\simeq0.251$ T, close to the upper edge near 0.252 T for $0.002\leq\alpha\leq0.0027$ \cite{r28}. At the lower edge, pump-induced strain lets magnons penetrate the front, and onset moves to higher drive as damping increases. Near $\alpha=0.0014$, the instability windows of the front and radiating modes meet, and broadband or transient responses often replace clean combs.

For experimental realization, the self-oscillation threshold in the reference geometry corresponds to an incident spin-wave power of about 5~nW and a precession cone angle of roughly $23^\circ$ in the lead \cite{r28}. A microwave-driven meander-line antenna could enhance spin-wave injection through wave-vector matching \cite{connelly2021}. Low-damping CSL hosts such as Cu$_2$OSeO$_3$ are promising candidates for observing backaction-driven self-oscillation \cite{r32,r33,r27}.

\textit{Conclusion}---A pinned CSL can act as a self-oscillating magnetic Bragg mirror under monochromatic spin-wave pumping. The instantaneous-response control on the same pump-periodic orbit shows that retarded magnon backaction is necessary for the tested front-mode instability. Net Stokes scattering balances phason dissipation in the saturated state, while the reflected comb spacing tracks the phason frequency as the drive amplitude is varied. Our findings establish a route to controlling magnon spectra through phason self-oscillation at fixed pump frequency.

\textit{Acknowledgments}---{We acknowledge the financial support from the National Key Research and Development Program of China (Grant No. 2023YFA1406603, 2024YFA1408801) and the National Natural Science Foundation of China (Grant No. 12574125).}

\textit{Data availability}---The data supporting this study are publicly available in \cite{data2026}.

\let\standardbibfont\bibfont

\let\bibfont\standardbibfont

\twocolumngrid

\section*{End Matter}

\textit{A. Micromagnetic model and pump detuning.}---For CrNb$_3$S$_6$ we use $A=1.42$ pJ/m, $D=0.369$ mJ/m$^2$, $M_s=129$ kA/m, and hard-axis anisotropy $K_u=124$ kJ/m$^3$ along the wire \cite{r26}. The reference chain and MuMax3 (rigid) independently implement the same micromagnetic model, with a rigid $40\times40$ nm$^2$ cross section, 1.5-nm longitudinal cells, and full magnetostatic interactions. MuMax3 (full 3D) resolves the cross section with an $8\times8$ mesh, allowing transverse variations in magnetization. In Fig.~\ref{fig:2}(a), $\Gamma$ is obtained from chain Floquet analysis or exponential fits to the MuMax3 front-kink oscillations. Both datasets in Fig.~\ref{fig:2}(c) use the reference chain. Periodic boundary conditions are used only for auxiliary ring calculations. The 100-kink ring in Fig.~\ref{fig:1}(c) identifies the second Bragg gap, the lowest gap with both edges accessible to propagating lead magnons.

The ring dispersion locates the bulk gap, whereas the weak-drive reflectance of the finite wire determines the detuning used to compare meshes. On each mesh we place the pump 0.34--0.35 of the reflection peak's full width at half maximum above its lower half-maximum frequency \cite{r28}. Reducing the longitudinal cell size from 1.5 to 0.75 nm shifts the reflection peak downward by about 55 MHz, enough to change appreciably the position of a fixed pump relative to the peak. At matched detuning, the instability persists and the phason frequencies agree within 5\%. The peak squared displacement $U^2$ increases by about 75\%, showing the greater mesh sensitivity of the saturated amplitude.

\textit{B. Periodic orbit and phason branch identification.}---Let $\mathcal P_b$ advance the chain by one pump period $T_{\mathrm p}$ from a fixed antenna phase. We find the pump-periodic orbit by Newton shooting on $\mathcal P_b(\mathbf x)=\mathbf x$, using two tangent-plane coordinates per spin. The orbit includes the steady displacement of the kinks and their motion within a pump cycle. Its stroboscopic configuration repeats even at drives where small perturbations grow. This allows the solution to be continued through the unstable interval and used as the carrier reference in Fig.~\ref{fig:3}(c). The derivative $D\mathcal P_b$ is the monodromy matrix. Its multipliers $\mu$ give the exponents $\lambda=T_{\mathrm p}^{-1}\ln\mu$ in Fig.~\ref{fig:2}(a). We report the representative with the smallest $|\operatorname{Im}\lambda|$ \cite{r28}.

A phason rung labels a collective displacement mode of the undriven, pinned kink chain. To identify it, we project the in-plane magnetization perturbation onto translations of the individual equilibrium kink profiles. We initially retain modes for which these translations account for more than half of the in-plane weight. As $b$ increases, we follow the complex exponent and check the displacement-profile overlap where available. Frequency ordering alone interchanges the two lowest branches at stronger drive. The rung label thus records the mode's origin even as its displacement becomes concentrated near the source. For Fig.~\ref{fig:2}(d), a progressive phase shift of the kink displacements into the interior identifies traveling phason motion. The guide $f_{\rm rep}=(0.333+13.4/N_{\rm kink})$ GHz uses the largest-amplitude state in each sampled window with $N_{\rm kink}\geq44$. This empirical fit summarizes the sampled finite lengths \cite{r28}.

The resolved-cross-section check starts from the chain orbit at the same pump phase, copied onto an $8\times8$ transverse mesh. We implement the monoaxial Dzyaloshinskii--Moriya field explicitly on this mesh \cite{r35}, displace the six front kinks by 0.2 nm, and follow their motion for 200 ns. The copied texture can relax transversely. We use growth and decay in these runs to bracket the instability window. Quantitative three-dimensional Floquet exponents would require a periodic orbit computed on the resolved mesh itself. Separate ramped runs at $b=0.24$ T recover a saturated comb. Transverse meshes of $6\times6$, $8\times8$, and $10\times10$ cells give repetition frequencies of 0.3579, 0.3588, and 0.3576 GHz, respectively \cite{r28}.

\textit{C. Response kernels and mode matching.}---The zero harmonic in Fig.~\ref{fig:3}(a) is defined in a periodic tangent frame following the pump-periodic orbit. We use the frame and basis-rotation term specified in Sec.~S1~G of the Supplemental Material to Ref.~\cite{r28}. Retaining pump harmonics $|n|\leq J$, we write the perturbation as $\boldsymbol{\xi}(t)=e^{\lambda t}\sum_{n=-J}^{J}\mathbf c_n e^{in\omega_{\mathrm p}t}$. The coefficient $\mathbf c_0$ describes the slow perturbation in these coordinates, and the blocks $Q=\{n:0<|n|\leq J\}$ describe its modulation within a pump cycle. Eliminating $Q$ gives \cite{r36}
\begin{equation}
\begin{aligned}
\lambda\mathbf c_0&=
\bigl[H_{00}+\Sigma_H(\lambda)\bigr]\mathbf c_0,\\
\Sigma_H(\lambda)&=
H_{0Q}(\lambda I-H_{QQ})^{-1}H_{Q0}.
\end{aligned}
\end{equation}
In the instantaneous control, the eliminated harmonics take their zero-frequency response to the current $\mathbf c_0$. We set $\lambda=0$ inside the resolvent and solve for $\lambda$ on the left. The orbit, $H_{00}$, and the full dipolar interaction are common to the two calculations. We match full-response and instantaneous modes by the normalized overlap of their zero-harmonic profiles, allowing the profile to change. The overlaps are 0.84--0.95 at the three reference-mesh points and 0.943 between the two partners on the matched-detuning 0.75-nm mesh. At the reference-mesh points, the $J=6$ full-response rates agree with independent monodromy rates within $5.2\times10^{-6}$ ns$^{-1}$. Increasing $J$ from 4 to 6 changes the instantaneous damping by at most 0.0041 ns$^{-1}$ \cite{r28}.

The CMT comparison in Fig.~\ref{fig:3}(b) uses its own steady solution in the pump frame. The ring bands fix $v$ and $\kappa$, damped magnon modes give $\eta$, and traveling and standing nonlinear Bloch waves fix the two Kerr coefficients. The kink mass comes from the out-of-plane tilt accompanying translation. Projecting the Gilbert loss onto the same translation gives
\begin{equation}
\Gamma_0=\alpha\frac{\gamma}{2M_s}
\frac{\langle(\phi')^2\rangle}
     {\langle\phi'H_\theta^{-1}\phi'\rangle},
\end{equation}
where $\phi'$ is the spatial derivative of the equilibrium in-plane angle and $H_\theta$ is the out-of-plane energy Hessian. Here the brackets denote longitudinal spatial inner products. The plotted curves use $k_s=1.68\times10^{11}$ N/m$^3$. Calibrating to the undamped fundamental shifts the upper CMT crossing from 0.280 to 0.284 T \cite{r28}.

For Eq.~(\ref{eq:gain}), $\Omega_0^2=\mathbf e^\dagger\mathbf K_{\rm eff}\mathbf e/(M\mathbf e^\dagger\mathbf e)$ retains the direct force derivative in $\mathbf K_{\rm eff}$. To resolve the sideband work, we prescribe the same complex displacement profile $\mathbf e$ for both channels. Both sidebands propagate with their full Kerr coupling and zero incident sideband amplitudes. We separate their contributions when evaluating the force. For $\nu=\mathrm S,\mathrm{AS}$, the projected channel stiffness is $K_\nu(\Omega)=\mathbf e^\dagger\boldsymbol{\Sigma}_\nu(i\Omega)\mathbf e/(\mathbf e^\dagger\mathbf e)=|K_\nu|e^{i\phi_\nu}$. With the $e^{i\Omega t}$ convention, its contribution to the cycle-averaged work is proportional to $|K_\nu|\sin\phi_\nu$. These channel forces retain their zero-frequency parts. The retarded contribution is obtained separately by subtracting the zero-frequency force response evaluated on the same prescribed motion \cite{r28}.

\textit{D. Carrier reference and line-resolved work.}---A source-side probe samples the interference of the incident and reflected carrier. To obtain the carrier reflectance $R=P_{\rm refl}/P_{\rm in}$ in Fig.~\ref{fig:3}(c), we demodulate the transverse magnetization at $f_{\mathrm p}$, fit the two counterpropagating waves over 20 cells in the clean lead, and convert their fitted amplitudes to traveling-wave powers. The open stars use 490 pump periods of the continued orbit. Inside the instability window the filled points use the saturated record from 260 to 460 ns. This comparison accounts for the deformation of the pump-periodic orbit while allowing further changes in the mean kink positions during self-oscillation.

The weight in Eq.~(\ref{eq:MR}) follows from projection onto the slow phase. Write the unit magnetization as a smooth map $\mathbf m_i(\theta,\varphi)$, $2\pi$-periodic in both the pump phase $\theta$ and the phason phase $\varphi$, with spatially varying but time-independent Gilbert damping $\alpha_i$. For incommensurate frequencies the time average equals the average over the two-phase torus. The antenna field depends only on $\theta$, and the derivative of the periodic internal energy with respect to $\varphi$ averages to zero. The remaining precessional term is proportional to the degree of the map from the torus to the spin sphere. In the zero-amplitude limit at the secondary Hopf onset, the magnetization is independent of $\varphi$. The degree is therefore zero in every cell and remains zero along the smooth branch. The slow-phase projection then gives \cite{r28}
\begin{equation}
\sum_i\alpha_i\Delta V\,
\left\langle
\dot{\mathbf m}_i\cdot\partial_\varphi\mathbf m_i
\right\rangle=0.
\end{equation}
For a Fourier component $(m,n)$, the two derivatives supply factors $i\omega_{mn}$ and $in$, respectively. Its contribution to this identity is proportional to $n\omega_{mn}$, whereas its Gilbert loss is proportional to $\omega_{mn}^2$. Expressing the identity in terms of the line losses and separating the purely slow terms, $P_{\rm ph}=\sum_{n>0}D_{0n}$, gives

\begin{equation}
0=\frac{P_{\rm ph}}{\omega_r}
+\sum_{m\geq1,n}\frac{nD_{mn}}{\omega_{mn}},
\qquad \omega_r=2\pi f_{\rm rep}.
\end{equation}

Solving for $P_{\rm ph}$ yields the weight $-n\omega_r/\omega_{mn}$ in Eq.~(\ref{eq:MR}). Each conjugate pair is counted once, with the signed $\omega_{mn}$ retained when the remaining pairs are represented by $m\geq1$.

We extract the line losses from Hann-windowed records spanning 600 or 1000 pump periods, assigning each spectral bin to the nearest resolved line and counting each conjugate pair once. The spatial sum includes the leads and absorbers. At $b=0.24$ T, 38\% of the first Stokes line's total Gilbert loss occurs on the source side, while 99\% of the first anti-Stokes line's loss occurs inside the lattice. These fractions locate dissipation. The reflected power is obtained separately from the traveling-wave flux in the lead \cite{r28}.

\textit{E. Operating-window protocol.}---Each point in Fig.~\ref{fig:4}(a) uses 20 ns at $0.6b$ followed by 200 ns at $b$, with the spectrum taken over the final 160 ns. The Floquet boundary in the same panel is obtained by following an infinitesimal perturbation of the periodic orbit. At sampled points near that boundary, the amplitude growth time $\tau_{\rm g}=1/(-\Gamma)$ can reach 100 ns. Reaching saturation can require several such time constants, making the observation time relevant to the spectral classification. The gray region in Fig.~\ref{fig:4}(a) includes runs with broadband spectra in which the first Stokes peak lies less than 60 dB above the spectral median, as well as runs whose oscillation amplitudes continue to grow or decay during the observation interval. At lower damping, clean combs also emerge on the first and third phason branches \cite{r28}. Competition among unstable phason modes may broaden the spectrum and reduce the comb-line contrast.

We tested the scaling in Fig.~\ref{fig:4}(b) by pooling the gain curves at four damping values and predicting the crossings at the fifth. The upper front-mode edge is recovered within 3.4 mT. The rising flank is more sensitive to drive-induced deformation, and the interpolation misses the 8-mT-wide window at $\alpha=0.0027$. These tests quantify the accuracy of the upper-edge interpolation and show that the scaled curves can miss narrow windows near threshold \cite{r28}.

\begin{thebibliography}{99}

\bibitem{photonic}
J. D. Joannopoulos, P. R. Villeneuve, and S. Fan, Photonic crystals: putting a new twist on light, \href{https://doi.org/10.1038/386143a0}{Nature \textbf{386}, 143 (1997)}.

\bibitem{robertson}
W. M. Robertson, G. Arjavalingam, R. D. Meade, K. D. Brommer, A. M. Rappe, and J. D. Joannopoulos, Measurement of photonic band structure in a two-dimensional periodic dielectric array, \href{https://doi.org/10.1103/PhysRevLett.68.2023}{Phys. Rev.~Lett. \textbf{68}, 2023 (1992)}.

\bibitem{fibergrating}
K. O. Hill and G. Meltz, Fiber Bragg grating technology fundamentals and overview, \href{https://doi.org/10.1109/50.618320}{J. Lightwave Technol. \textbf{15}, 1263 (1997)}.

\bibitem{optocrystal}
M. Eichenfield, J. Chan, R. M. Camacho, K. J. Vahala, and O. Painter, Optomechanical crystals, \href{https://doi.org/10.1038/nature08524}{Nature \textbf{462}, 78 (2009)}.

\bibitem{r1}
M. Aspelmeyer, T. J. Kippenberg, and F. Marquardt, Cavity optomechanics, \href{https://doi.org/10.1103/RevModPhys.86.1391}{Rev.~Mod. Phys. \textbf{86}, 1391 (2014)}.

\bibitem{arcizet}
O. Arcizet, P.-F. Cohadon, T. Briant, M. Pinard, and A. Heidmann, Radiation-pressure cooling and optomechanical instability of a micromirror, \href{https://doi.org/10.1038/nature05244}{Nature \textbf{444}, 71 (2006)}.

\bibitem{r2}
T. J. Kippenberg, H. Rokhsari, T. Carmon, A. Scherer, and K. J. Vahala, Analysis of radiation-pressure induced mechanical oscillation of an optical microcavity, \href{https://doi.org/10.1103/PhysRevLett.95.033901}{Phys. Rev.~Lett. \textbf{95}, 033901 (2005)}.

\bibitem{carmon}
T. Carmon, H. Rokhsari, L. Yang, T. J. Kippenberg, and K. J. Vahala, Temporal behavior of radiation-pressure-induced vibrations of an optical microcavity phonon mode, \href{https://doi.org/10.1103/PhysRevLett.94.223902}{Phys. Rev.~Lett. \textbf{94}, 223902 (2005)}.

\bibitem{karrai}
K. Karrai, I. Favero, and C. Metzger, Doppler Optomechanics of a Photonic Crystal, \href{https://doi.org/10.1103/PhysRevLett.100.240801}{Phys. Rev.~Lett. \textbf{100}, 240801 (2008)}.

\bibitem{brillouin}
B. J. Eggleton, C. G. Poulton, P. T. Rakich, M. J. Steel, and G. Bahl, Brillouin integrated photonics, \href{https://doi.org/10.1038/s41566-019-0498-z}{Nat. Photonics \textbf{13}, 664 (2019)}.

\bibitem{kang}
M. S. Kang, A. Nazarkin, A. Brenn, and P. St. J. Russell, Tightly trapped acoustic phonons in photonic crystal fibres as highly nonlinear artificial Raman oscillators, \href{https://doi.org/10.1038/nphys1217}{Nat. Phys. \textbf{5}, 276 (2009)}.

\bibitem{magnonreview}
A. V. Chumak, A. A. Serga, and B. Hillebrands, Magnonic crystals for data processing, \href{https://doi.org/10.1088/1361-6463/aa6a65}{J. Phys. D: Appl. Phys. \textbf{50}, 244001 (2017)}.

\bibitem{grooves}
A. V. Chumak, A. A. Serga, B. Hillebrands, and M. P. Kostylev, Scattering of backward spin waves in a one-dimensional magnonic crystal, \href{https://doi.org/10.1063/1.2963027}{Appl. Phys. Lett. \textbf{93}, 022508 (2008)}.

\bibitem{r8}
Y. Togawa, T. Koyama, K. Takayanagi, S. Mori, Y. Kousaka, J. Akimitsu, S. Nishihara, K. Inoue, A. S. Ovchinnikov, and J. Kishine, Chiral magnetic soliton lattice on a chiral helimagnet, \href{https://doi.org/10.1103/PhysRevLett.108.107202}{Phys. Rev.~Lett. \textbf{108}, 107202 (2012)}.

\bibitem{r9}
J. Kishine and A. S. Ovchinnikov, Theory of spin resonance in a chiral helimagnet, \href{https://doi.org/10.1103/PhysRevB.79.220405}{Phys. Rev.~B \textbf{79}, 220405(R) (2009)}.

\bibitem{r10}
Y. Shimamoto, Y. Matsushima, T. Hasegawa, Y. Kousaka, I. Proskurin, J. Kishine, A. S. Ovchinnikov, F. J. T. Goncalves, and Y. Togawa, Observation of collective resonance modes in a chiral spin soliton lattice with tunable magnon dispersion, \href{https://doi.org/10.1103/PhysRevLett.128.247203}{Phys. Rev.~Lett. \textbf{128}, 247203 (2022)}.

\bibitem{honda}
T. Honda, Y. Yamasaki, H. Nakao, Y. Murakami, T. Ogura, Y. Kousaka, and J. Akimitsu, Topological metastability supported by thermal fluctuation upon formation of chiral soliton lattice in CrNb$_3$S$_6$, \href{https://doi.org/10.1038/s41598-020-74945-6}{Sci. Rep. \textbf{10}, 18596 (2020)}.

\bibitem{sans}
S. Mühlbauer \textit{et al.}, Magnetic small-angle neutron scattering, \href{https://doi.org/10.1103/RevModPhys.91.015004}{Rev.~Mod. Phys. \textbf{91}, 015004 (2019)}.

\bibitem{bykov}
A. A. Bykov, N. M. Chubova, E. V. Altinbaev, Yu. Kousaka, A. S. Ovchinnikov, J. Kishine, and S. V. Grigoriev, Magnetic phase diagram of Cr$_{1/3}$NbS$_2$: SANS study, \href{https://doi.org/10.1016/j.jssc.2023.123951}{J. Solid State Chem. \textbf{322}, 123951 (2023)}.

\bibitem{r11}
I. Proskurin, A. S. Ovchinnikov, J. Kishine, and R. L. Stamps, Cavity optomechanics of topological spin textures in magnetic insulators, \href{https://doi.org/10.1103/PhysRevB.98.220411}{Phys. Rev.~B \textbf{98}, 220411(R) (2018)}.

\bibitem{kim2018}
S. K. Kim, O. Tchernyshyov, V. Galitski, and Y. Tserkovnyak, Magnon-induced non-Markovian friction of a domain wall in a ferromagnet, \href{https://doi.org/10.1103/PhysRevB.97.174433}{Phys. Rev.~B \textbf{97}, 174433 (2018)}.

\bibitem{heins2026}
C. Heins, L. Körber, J.-V. Kim, T. Devolder, J. H. Mentink, A. Kákay, J. Fassbender, K. Schultheiss, and H. Schultheiss, Self-induced Floquet magnons in magnetic vortices, \href{https://doi.org/10.1126/science.adq9891}{Science \textbf{391}, 190 (2026)}.

\bibitem{liu2026}
Y. Liu, J. Liu, T. Gong, Z. Zeng, X. Gao, K. Chang, and P. Yan, Rotational Doppler effect and helimagnon frequency comb in sliding magnetic spirals, \href{https://doi.org/10.48550/arXiv.2611.08873}{arXiv:2611.08873 (2026)}.

\bibitem{r26}
V. Laliena, S. Bustingorry, and J. Campo, Dynamics of chiral solitons driven by polarized currents in monoaxial helimagnets, \href{https://doi.org/10.1038/s41598-020-76903-8}{Sci. Rep. \textbf{10}, 20430 (2020)} ($K=-124$ kJ/m$^3$ there, a hard axis in their sign convention).

\bibitem{r29}
A. Vansteenkiste, J. Leliaert, M. Dvornik, M. Helsen, F. Garcia-Sanchez, and B. Van Waeyenberge, The design and verification of MuMax3, \href{https://doi.org/10.1063/1.4899186}{AIP Adv. \textbf{4}, 107133 (2014)}.

\bibitem{r30}
A. J. Newell, W. Williams, and D. J. Dunlop, A generalization of the demagnetizing tensor for nonuniform magnetization, \href{https://doi.org/10.1029/93JB00694}{J. Geophys. Res. \textbf{98}, 9551 (1993)}.

\bibitem{r28}
S. Zhang, M. Wu, J. Niu, Z. Zhu, H. Xu, M. Yin, and R. Liu, Retarded magnon backaction and mode selection in a chiral soliton lattice, companion manuscript (2026).

\bibitem{r36}
B. Deconinck and J. N. Kutz, Computing spectra of linear operators using the Floquet--Fourier--Hill method, \href{https://doi.org/10.1016/j.jcp.2006.03.020}{J. Comput. Phys. \textbf{219}, 296 (2006)}.

\bibitem{r13}
Z. Wang, H. Y. Yuan, Y. Cao, Z.-X. Li, R. A. Duine, and P. Yan, Magnonic frequency comb through nonlinear magnon-skyrmion scattering, \href{https://doi.org/10.1103/PhysRevLett.127.037202}{Phys. Rev.~Lett. \textbf{127}, 037202 (2021)}.

\bibitem{r34}
H. Zhao, Q. Zheng, and P. Yan, Curvature-induced magnon frequency combs, \href{https://doi.org/10.1103/v6pf-rgv8}{Phys. Rev.~Lett. \textbf{136}, 256708 (2026)}.

\bibitem{r31}
J. M. Manley and H. E. Rowe, Some general properties of nonlinear elements. Part I. General energy relations, \href{https://doi.org/10.1109/JRPROC.1956.275145}{Proc. IRE \textbf{44}, 904 (1956)}.

\bibitem{connelly2021}
D. A. Connelly, G. Csaba, H. R. O. Aquino, G. H. Bernstein, A. Orlov, W. Porod, and J. Chisum, Efficient electromagnetic transducers for spin-wave devices, \href{https://doi.org/10.1038/s41598-021-97627-3}{Sci. Rep. \textbf{11}, 18378 (2021)}.

\bibitem{r32}
V. Ukleev, A. Magrez, and J. S. White, Magnetic field-induced chiral soliton lattice in the bulk magnetoelectric helimagnet Cu$_2$OSeO$_3$, \href{https://doi.org/10.1063/5.0289322}{J. Appl. Phys. \textbf{138}, 103905 (2025)}.

\bibitem{r33}
I. Stasinopoulos, S. Weichselbaumer, A. Bauer, J. Waizner, H. Berger, S. Maendl, M. Garst, C. Pfleiderer, and D. Grundler, Low spin wave damping in the insulating chiral magnet Cu$_2$OSeO$_3$, \href{https://doi.org/10.1063/1.4995240}{Appl. Phys. Lett. \textbf{111}, 032408 (2017)}.

\bibitem{r27}
M. Weiler, A. Aqeel, M. Mostovoy, A. Leonov, S. Geprägs, R. Gross, H. Huebl, T. T. M. Palstra, and S. T. B. Goennenwein, Helimagnon resonances in an intrinsic chiral magnonic crystal, \href{https://doi.org/10.1103/PhysRevLett.119.237204}{Phys. Rev.~Lett. \textbf{119}, 237204 (2017)}.

\bibitem{data2026}
S. Zhang, Data to support figures, Zenodo, 2026, \href{https://doi.org/10.5281/zenodo.24220818}{https://doi.org/10.5281/zenodo.24220818}.

\bibitem{r35}
S. Rohart and A. Thiaville, Skyrmion confinement in ultrathin film nanostructures in the presence of Dzyaloshinskii-Moriya interaction, \href{https://doi.org/10.1103/PhysRevB.88.184422}{Phys. Rev.~B \textbf{88}, 184422 (2013)}.

\end{thebibliography}
\end{document}